\documentclass[a4paper,12pt]{article}
\usepackage[english]{babel}
\usepackage[utf8x]{inputenc}
\usepackage{textgreek}
\usepackage[T1]{fontenc}
\usepackage{setspace}
\usepackage[a4paper,top=3cm,bottom=2cm,left=2cm,right=2cm,marginparwidth=1.75cm]{geometry}

\usepackage{amsmath}
\usepackage{amssymb}
\usepackage{graphicx}
\usepackage[colorinlistoftodos]{todonotes}
\usepackage[colorlinks=true, allcolors=black]{hyperref}
\usepackage{caption}
\usepackage{subcaption}
\usepackage{sectsty}
\usepackage{float}
\usepackage{titling} 
\usepackage{blindtext}

\usepackage[colorinlistoftodos]{todonotes}
\usepackage{xcolor}
\usepackage{chemformula}
\usepackage[version=4]{mhchem}
\definecolor{darkgreen}{rgb}{0.0, 0.4, 0.0}
\usepackage{cancel}
\usepackage{csquotes}

\usepackage{lipsum}

\usepackage{authblk}
\usepackage{pdfpages}

\usepackage[backend=biber,style=numeric,sorting=none]{biblatex}
\DeclareBibliographyDriver{article}{%
  \printnames[][1-1]{author}
  \setunit{\addcomma\space}%
  \printfield{title}%
  \setunit{\addcomma\space}%
  \printfield{journaltitle}%
  \setunit{\addcomma\space}%
  \printfield{volume}%
  \setunit{\addnbspace}%
  \printfield{number}%
  \setunit{\addcomma\space}%
  \printfield{pages}%
  \setunit{\addcomma\space}%
  \printfield{year}%
  \setunit{\addcomma\space}%
  \printfield{doi}%
  \finentry
}

\begin{document}




\title{\textbf{Charge-Tunable Optical and Vibrational Fingerprints of Odd [n]Cumulenes\\ for Organic Electronics}}
\author[1]{M. Agozzino \thanks{These authors contributed equally to this work}}
\author[2]{C. Picarelli $^*$}
\author[1]{C. Notarnicola}
\author[3]{V. S. Patel}
\author[3]{R. R. Tykwinski}
\author[2]{M. Tommasini}
\author[1]{C. S. Casari \thanks{Corresponding author}}


\affil[1]{Dipartimento di Energia, Micro and Nanostructured Materials Laboratory – NanoLab, Politecnico di Milano, Via Lambruschini 8, Milano, 20156 Italy}
\affil[2]{Dipartimento di Chimica, Materiali e Ingegneria Chimica "Giulio Natta", Politecnico di Milano, Piazza Leonardo da Vinci 32, 20133, Milano, Italy}
\affil[3]{Department of Chemistry, University of Alberta, Edmonton, AB, T6G 2G2 Canada}
\predate{\vspace{-10pt}}  
\date{}  
\postdate{\vspace{-10pt}}  
\maketitle

\begin{abstract}
\noindent Carbon Atomic Wires (CAWs), based on carbon in the sp hybridisation state, are important as tunable building blocks for molecular electronics. Yet, few studies have directly investigated the effects of charge injection on their structure and optical response. This represents a fundamental obstacle as the material properties are expected to be highly influenced by the presence of excess charge carriers during device operation. Here, we employ \textit{in operando} UV–Visible and Raman spectroelectrochemistry to directly produce and characterize the accessible charge states of phenyl-capped cumulenes in solution. By comparing odd [n]cumulenes of increasing conjugation length, we show the progressive redshift of the optical absorption induced by reduction and oxidation correlates with the stiffening of the Raman-active effective conjugation coordinate mode and thus an increase in bond length alternation along the sp carbon chain. Density functional theory calculations, supported by Fukui-function analysis, confirm that the injected charge is preferentially localized on the sp-carbon chain. These results provide a basis for the rational design of CAW-based devices and establish the charge state as an additional, reversible parameter for tuning the electronic and vibrational properties of CAWs
\end{abstract}

\pagenumbering{roman}

\clearpage

\pagenumbering{arabic}

\section{Introduction}
In the design of conducting polymers, nanomaterials, and small molecules for organic electronics, $\pi$-electron conjugation is achieved by suitably arranging carbon atoms in the sp$^2$ hybridisation state \cite{https://doi.org/10.1002/adma.200501152}. However, this approach often overlooks the ability of carbon to form conjugated structures also in the sp hybridisation state, in which atoms can link to form potentially infinite linear chains maximizing pi-electron conjugation. This structure is commonly known as carbyne and represents the elusive sp-carbon allotrope. Carbyne can ideally adopt two limiting configurations: polyyne and cumulene. Semiconducting polyyne features alternating single and triple bonds, whereas metallic cumulene exhibits equalized double bonds. \cite{casari_carbon-atom_2016, casari_carbyne_2018}.\\
Given its outstanding predicted electronic \cite{https://doi.org/10.1002/open.201500154} and thermal \cite{wang_ballistic_2015} transport properties, carbyne would represent a truly one-dimensional atomic wire for nanoscale electronics. Yet, this perspective remains largely speculative, as its limited stability hinders progress towards the synthesis of longer chains \cite{arora_monodisperse_2023, gao_loss_2020, januszewski_synthesis_2014}.\\
Finite chains acting as Carbon Atomic Wires (CAWs) have instead been extensively studied. In this regime, strong size confinement results in length-dependent properties, including the optical gap \cite{januszewski_synthesis_2014}, electron--phonon coupling \cite{marabotti_electron-phonon_2022}, and Raman signature \cite{marabotti_synchrotron-based_2024}. This broad tunability underlies the appeal of CAWs for molecular electronics \cite{bryce_review_2021}, which may be even greater than that of longer chains exhibiting more favourable, yet largely length-independent, properties \cite{doi:10.1021/acs.nanolett.0c03794}.\\
While the number of carbon atoms can serve as the primary design parameter for engineering the gap in CAWs, the nature of the terminal groups can also have a profound effect on the electronic structure of sp-carbon systems \cite{peggiani_solvent-dependent_2020, doi:10.1021/acs.jpca.3c07915}. Only recently junctions have been fabricated between electrodes and chains without capping groups \cite{morris_charge_2026}. Moreover, it has been demonstrated that termination can influence intermolecular charge transport by controlling solid-state packing \cite{sun_tetra4-hexylphenyl_2025}. Finally, strain can also play a role, inducing a semiconductor-to-metal transition in short carbon chains \cite{la_torre_strain-induced_2015}.\\
What can be envisioned, then, is a new paradigm in which CAWs provide a platform for application-specific molecular design, where a solid understanding of structure--property relationships enables the customization of the sp-carbon backbone, tailoring its behaviour to specific application requirements. The feasibility of this approach has been demonstrated in pioneering studies in which short phenyl-capped cumulenes were employed as active materials in p-type organic field-effect transistors \cite{scaccabarozzi_field-effect_2020,pecorario_stable_2022} and aqueous electrochemical supercapacitors \cite{ghosh_cumulenic_2025}, while molecules comprising polyynic chains exhibited tunable emission in organic light-emitting diodes \cite{wu_carbazoleoxadiazole_2014, doi:10.1021/acsami.0c21193}.\\

Key for the development these devices is understanding how injecting charge carriers affects the structure of CAWs \cite{sala_oxidation_2026}.
Stepwise chemical reduction of cumulenes results in a monotonic increase in bond-length alternation (BLA), inducing polyynic character \cite{spisak_structural_2019}. Conversely, even [n]cumulenes have been found to accommodate extra charge through core bending and twisting of the end groups from an orthogonal to a coplanar orientation upon charging \cite{zhou_bending_2024}. Computational insights indicate that even [n]cumulenes adopt bent structures to minimize electrostatic repulsion between charges localized on the terminal atoms, while odd [n]cumulenes experience a lower energy barrier for end-group torsion \cite{barquera-lozada_how_2020,zhou_bending_2024}. A recent study on the doping of tetraphenylbutatriene ([3]Ph) with FeCl$_3$ confirmed this structural modification and also revealed a strong red shift in the absorption onset, consistent with a reduction in the electronic gap \cite{sala_oxidation_2026}.\\
Charging of polyynic CAWs, instead, has been found to lead to a more equalized geometry (\textit{i.e.}, lower BLA). Indeed, calculations have allowed the interpretation of shifts in surface-enhanced Raman spectra as arising from partial charge transfer induced by plasmonic nanoparticles \cite{milani_charge_2011,milani_structure_2019}. Gold nanoparticles were also found to influence heavily the electronic structure of acetylenic chains, inducing a stabilizing effect on bundles of CAWs \cite{tarakeshwar_pseudocarbynes_2016}.\\

The results discussed above point towards a strong influence of the charge state on the behaviour of CAWs. However, the cited works rely on the interaction between the molecule and an external agent acting as a dopant. For this reason, observations often reflect the properties of a complex system rather than those intrinsic to the charged CAWs. A recent work showed attempts to address this issue by performing spectroelectrochemical measurements \cite{sala_oxidation_2026}. This approach allows the doped structure to be accessed in solution and thus enables a more direct interpretation of the observations.\\
Spectroelectrochemical methods have been extensively applied to the study of carbon nanomaterials, as they afford fine control over the Fermi energy while allowing the monitoring of process kinetics and flexible counter-ion selection. Processes involving the transfer of up to six electrons have been studied in C$_{60}$ fullerenes, while UV spectroscopy has enabled the tracking of changes in electronic level populations in carbon nanotubes. Raman spectroscopy has proven especially powerful for tracking chirality-related effects through the radial breathing mode \cite{kavan_spectroelectrochemistry_2007}, while in studies of doped graphene, the potential was found to influence the G-mode shift \cite{frank_raman_2015}.\\
A similar approach has also been applied to small organic molecules \cite{enengl_spectroelectrochemical_2015,enengl_spectroscopic_2016,ibanez_simultaneous_2016, schundelmeier_electrochemical_2017}, metal-organic frameworks \cite{usov_probing_2018}, and notably systems relying on acetylenic bridges. More specifically, spectroelectrochemical methods have been utilised to study phenylenediyne-bridged diradicals and diphenylacetylene complexes, by characterising their redox-generated species to evaluate charge distribution and electron transport efficiency across conjugated chains \cite{chong_one-electron_2014,mayorga-burrezo_allocation_2021}.\\

It must be noted that Raman spectroscopy is a particularly powerful tool for the study of sp-carbon nanomaterials, as these systems can host a collective vibration of the carbon atoms along the chain known as the Effective Conjugation Coordinate (ECC) mode. The ECC signal typically falls within an usually silent region (1800–2200 cm$^{-1}$) \cite{casari_carbon-atom_2016}, exhibits a large Raman cross-section \cite{doi:10.1021/acs.nanolett.0c02632}, and is highly sensitive to changes in $\pi$-conjugation \cite{casari_carbon-atom_2016, doi:10.1021/acs.jpca.3c07915}. In particular, an increase in the bond-length alternation (BLA) is generally associated with a shift of the ECC mode to higher frequencies \cite{casari_carbon-atom_2016}.\\

The goal of this work is thus to study the structural evolution of phenyl-terminated cumulenes across the full range of achievable charged states. UV--Visible and Raman spectroscopy measurements are performed at the working electrode interface in a miniaturized three-electrode electrochemical cell, while holding the potential required to access the desired charge states. The role of conjugation length is considered by focusing on cumulenes with an increasing number of cumulated double bonds, namely [3]Ph and tetraphenylhexapentaene ([5]Ph). Tetraphenylethene ([1]Ph) is used as a comparison to judge the role of the sp$^2$ termination in the response of [3]Ph and [5]Ph upon charging. The structures of [1]Ph, [3]Ph, and [5]Ph are reported in Figure~\ref{fig:cvstr}a.

 \section{Results and discussion}\label{sec2}
\begin{figure*}[h!]
\centerline{\includegraphics[width=\linewidth]{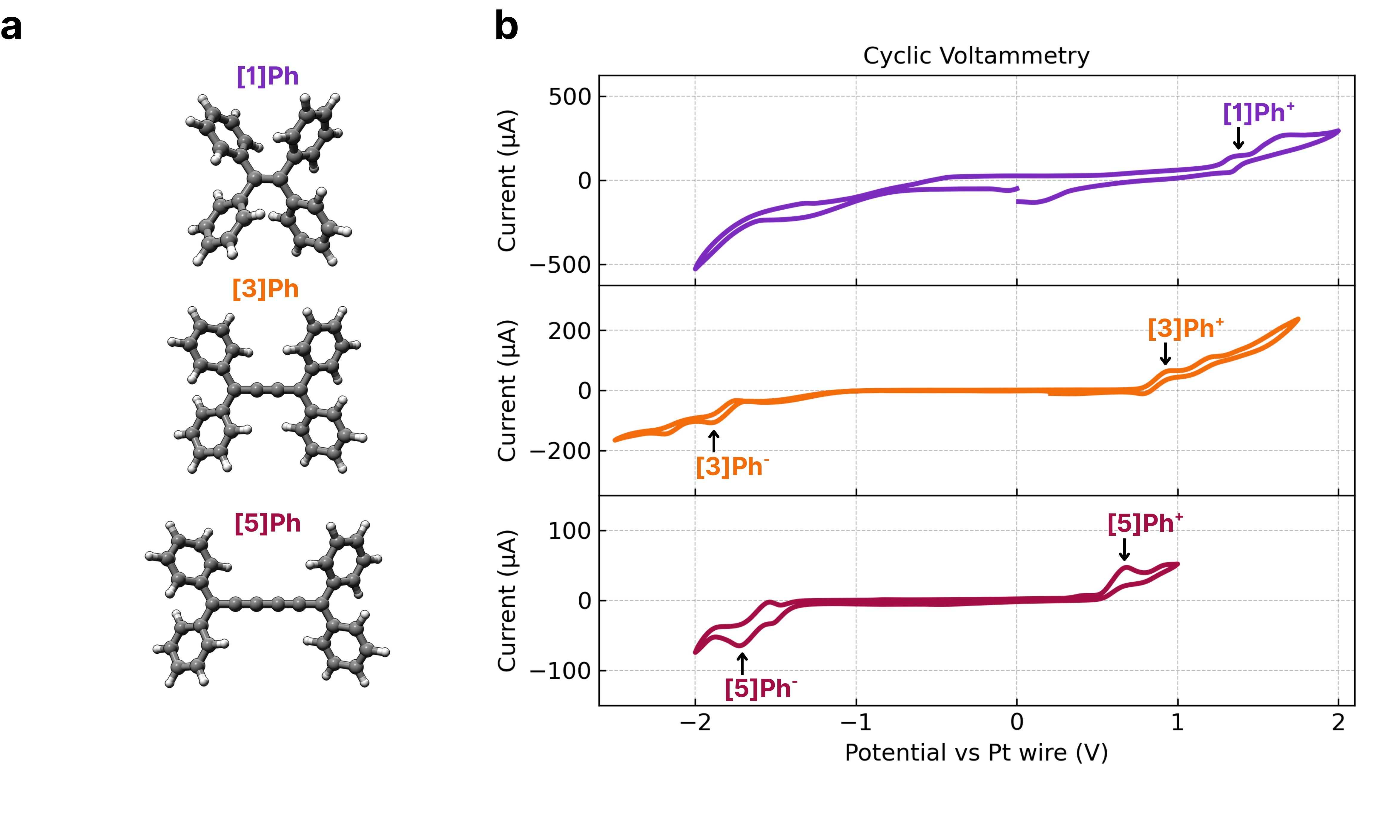}}
\caption{\textbf{a)} DFT optimised structures (B3LYP/6-311++G(d,p) with D3BJ empirical dispersion) of the molecules studied in this work. \textbf{b)} Cyclic voltammograms of [1]Ph, [3]Ph and [5]Ph in anhydrous and deaerated DCM with 0.1 M TBA-TFB as the supporting electrolyte. Analyte concentration was set at 2 mg/ml and measurements were conducted at 100 mV/s.\label{fig:cvstr}}
\end{figure*}

The first evidence suggesting the interest in performing \textit{in operando} spectroscopy on cumulenic CAWs comes from cyclic voltammetry (CV) measurements. Indeed, upon applying a potential, [1]Ph, [3]Ph, and [5]Ph exhibit evident color changes, clearly indicating an evolution of the optical gap and the electronic structure.\\
The voltammograms of the three species are reported in Fig.~\ref{fig:cvstr}b. [1]Ph presents only one reversible oxidation process, corresponding to a transition from colorless to purple. The voltammogram of [3]Ph is quite similar, with oxidation occurring at lower potentials and inducing a color change from yellow to blue. A reduction process is also evident, resulting in black reaction products. If the potential of the working elecrode is increased well beyond the first oxidation potential, the blue products turn red, and the color persists even after disconnecting the potential supply. The CV shape and the oxidation/reduction potentials are consistent with previous electrochemical studies on cumulenes \cite{sala_oxidation_2026}. [5]Ph can also undergo oxidation, but the corresponding reduction peak is absent, signaling an irreversible process. On the other hand, a reversible reduction process is present, evidenced by dark reaction products. The values of the peak oxidation and reduction potentials ($E_{p_{ox}}$ and $E_{p_{red}}$) for each charge-transfer process are reported in Table S1 of the Supporting Information (SI) where we also report the half-wave potential ($E_{1/2}=\left(E_{p_{ox}}+E_{p_{red}}\right)/2$).\\

It is quite clear that a longer \textit{sp} backbone results in a smaller separation between oxidation and reduction potentials. This can be rationalized by the length dependence of the electronic structure of CAWs: increasing the conjugation length progressively reduces the HOMO–LUMO gap, thereby facilitating charge-transfer processes \cite{doi:10.1021/acs.jpca.3c07915, doi:10.1021/acs.nanolett.0c03794}. The absence of a re-reduction peak in the CV of [5]Ph can be interpreted as resulting from the rapid degradation of the charged products, coherently with the known decrease in stability for longer CAWs \cite{peggiani_solvent-dependent_2020, januszewski_synthesis_2014}.\\

\begin{figure*}[h!]
\centerline{\includegraphics[width=\linewidth]{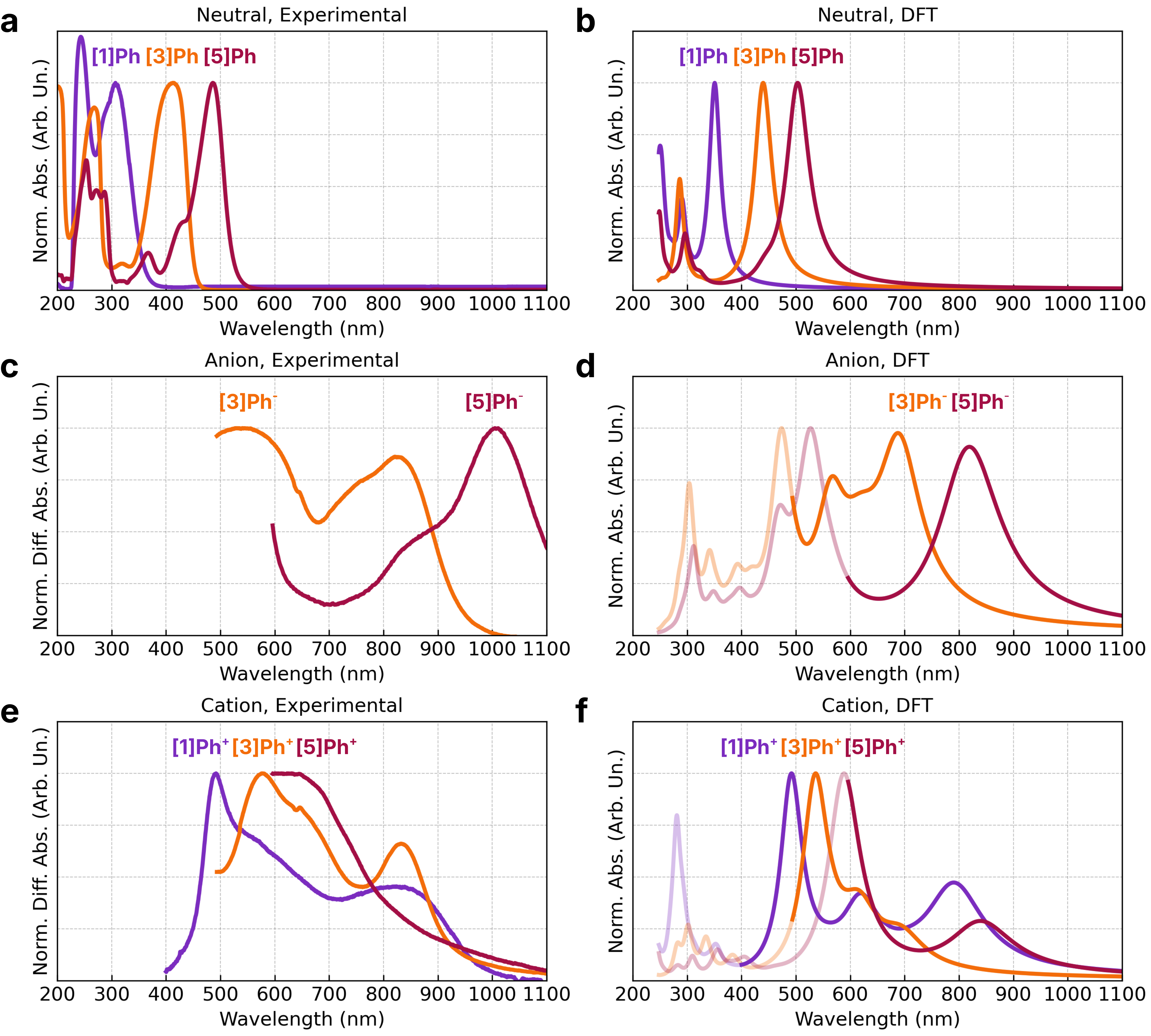}}
\caption{Experimental and calculated UV-Visible spectra of the phenyl-capped cumulenes in their neutral (\textbf{a} and \textbf{b}), negative (\textbf{c} and \textbf{d}) and positive (\textbf{e} and \textbf{f}) charged states. Spectra were acquired by performing potentiostatic measurements during acquisition. The working electrode potential was set to a value reported in Table S1 of the SI, in excess of the reduction/oxidation potential of the analyte. The calculated curves are shaded in the spectral regions where no experimental data are available.\label{fig:3}}
\end{figure*}

The design of the setup for performing \textit{in operando} measurements was chosen considering that the color change in the solution suggests that the reaction products are localized around the working electrode. The diagram in Fig. S1a in the SI represents the cuvette introduced into the UV--Visible spectrophotometer so that the working electrode crosses the light beam coming from the lamp. Measurements were conducted by recording transmittance values both at open-circuit potential and at the potential corresponding to the charge-transfer process of interest, $T_{OCP}$ and $T_E$ respectively. Differential absorbance was then calculated using Eq.~\ref{eq:1}.

\begin{equation}
\label{eq:1}
    A(\lambda)= A_{E}(\lambda)-A_{OCP}(\lambda)=-\log \left( \frac{T_{E}(\lambda)}{T_{OCP}(\lambda)}\right)
\end{equation}
It must be noted that, to ensure sufficient signal from the charged species, measurements were conducted on solutions with a high analyte concentration ($\approx 5\cdot10^{-3}$ M). For this reason, \textit{in operando} spectra are reported only for wavelengths greater than the absorption onset of the neutral species, as lower wavelengths correspond to insufficient signal reaching the detector. A threshold wavelength $(\lambda_{th})$ corresponding to $T_{OCP}(\lambda_{th}) \geq 50\%$ was chosen.\\
The setup developed to perform Raman spectroscopy (Fig. S1b of the SI) is more straightforward, as a three-electrode electrochemical setup was inserted in a quartz cuvette tilted at a 45$^\circ$ angle under a 20$\times$ long-working-distance objective. This configuration allowed the acquisition of Raman spectra by focusing the 532 nm and 660 nm excitation lasers on the working electrode surface. In both techniques, potentiostatic runs were started just before beginning the measurement, and the potential was kept constant throughout the acquisition. The potentials at which potentiostatic runs were performed to acquire \textit{in operando} Raman and UV--Visible spectra ($E_{Raman}$ and $E_{UV}$) are typically in excess of $E_{1/2}$ to ensure a sufficient concentration of reaction products. The values are reported in Table S1 of the SI.\\
The UV--Visible spectra of the neutral molecules clearly show how a longer conjugation length results in a lower HOMO--LUMO gap. From the spectra in Fig.~\ref{fig:3}a, the lowest-energy absorption peak is strongly red-shifted from [1]Ph ($\lambda_{max} = 307$ nm) to [3]Ph ($\lambda_{max} = 412$ nm) and [5]Ph ($\lambda_{max} = 486$ nm). This trend is well captured by the DFT-calculated spectra in Fig.~\ref{fig:3}b, which also reproduce both high and low energy absorption bands typical of phenyl-terminated cumulenes \cite{januszewski_synthesis_2014, sun_tetra4-hexylphenyl_2025}. Upon application of a reducing potential, a signal arises in the otherwise flat long-wavelength portion of the spectrum. The measured differential absorbance spectra are reported in Fig.~\ref{fig:3}c. This shift is consistent with a decrease in the gap upon addition of one electron.  Moreover, the spectrum of [3]Ph$^-$ shows a broad, low-energy absorption peak that can be interpreted as a polaronic feature \cite{https://doi.org/10.1002/pssa.200404331}. On the other hand, [5]Ph$^-$ shows an intense band at around 1000 nm; however, given the limited wavelength range of the instrument in the near-IR, it is not possible to assess whether it corresponds to the lowest-energy allowed transition. DFT-calculated spectra (Fig.~\ref{fig:3}d) indeed predict a high-intensity low-energy band, albeit at significantly higher energies.\\
When considering [3]Ph$^+$ (Fig.~\ref{fig:3}e), we find that the spectral shape is quite similar to the negatively charged state, possibly signaling a similar rearrangement of the electronic structure when one electron is either added or removed. The spectrum of the purely sp$^2$ reference [1]Ph$^+$ suggests that these low-energy features are likely due to the aryl termini, whose influence is still dominant given the short sp chain. The data recorded are also in agreement with what has been measured doping [3]Ph with FeCl$_3$ in a chloroform-nitromethane mixture \cite{sala_oxidation_2026}. Calculated spectra in Fig.~\ref{fig:3}f correctly reproduce the effect of chain length as well as the presence of low energy transitions. Remarkably, the highest absorption peak of each cumulene presents the same red-shift trend with increasing chain length observed for the neutral species.\\

A final remark can be made by considering the full dataset presented in Fig.~\ref{fig:3}. It is interesting to note how the charge state acts as a further degree of freedom in tuning the properties of cumulenic CAWs, progressively shifting the absorption pattern to higher wavelengths passing from a neutral to a negative ion to a positive ion. This trend is well captured by the DFT computations.
The overall mismatch between computed and measured transition energies could find a preliminary justification in the poor ability of DFT methods to capture the conjugation effects in CAWs \cite{WEIMER200577}. However, a deeper analysis reveals that the soft, low wavenumber normal mode involving the rotation of the aryl rings about their ipso-para axis can have a strong effect on the computed Raman and UV-visible spectra. Crucially, solvent intercalation could stabilise the displaced geometry and interfere with $\pi$-electron conjugation. An accurate simulation of this effect would require explicit solvent modeling \cite{tommasini2014, sun2022, ullrich2025}. A more in-depth discussion is presented in the SI.\\

\begin{figure*}[htb]
\centerline{\includegraphics[width=\linewidth]{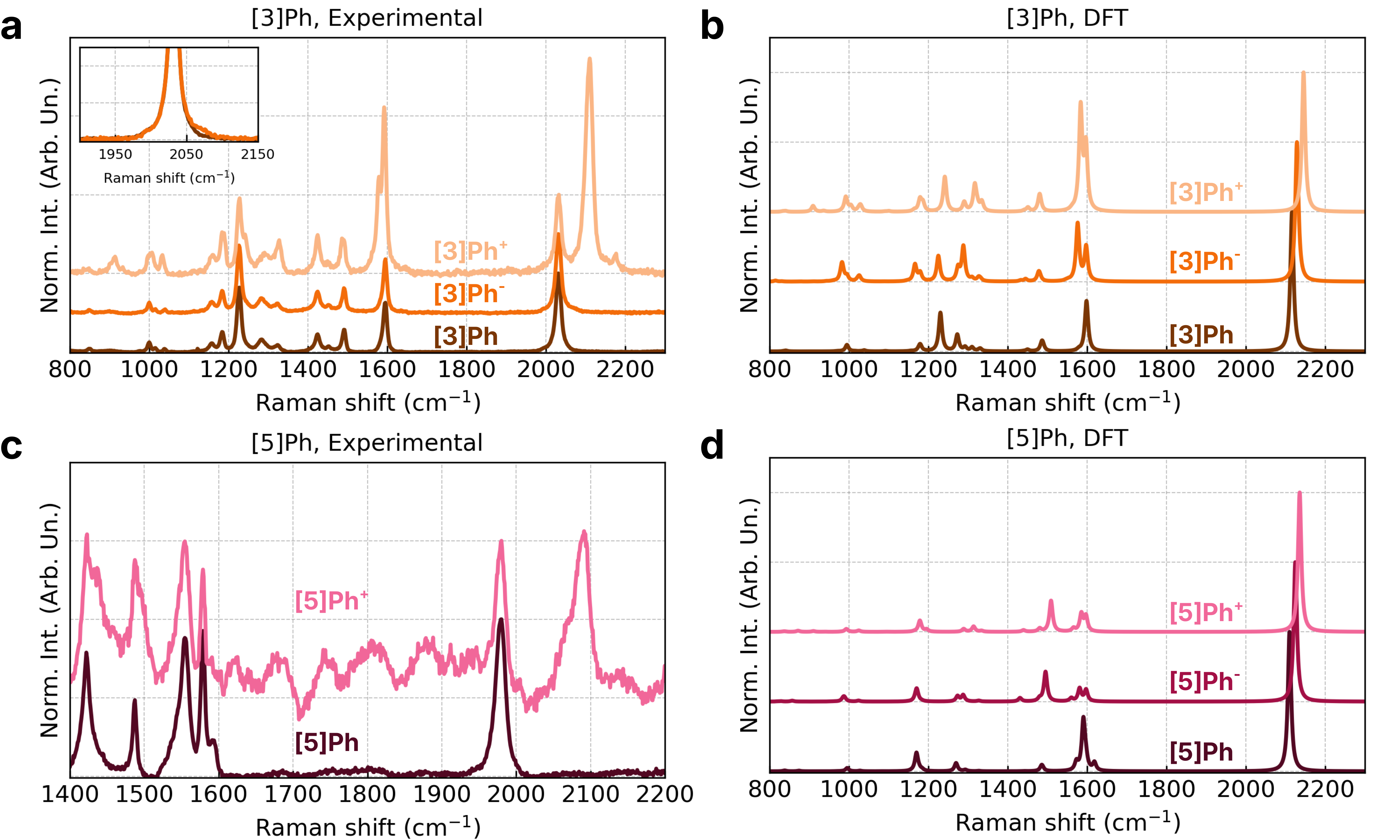}}
\caption{Experimental and calculated Raman spectra of [3]Ph (\textbf{a} and \textbf{b}) and [5]Ph (\textbf{c} and \textbf{d}) acquired by setting the working electrode potential to the values corresponding at the neutral molecule and at the different charged states. Measures on [3]Ph were conducted using a 532 nm laser while [5]Ph required the use of a 660 nm excitation to suppress luminescence in the neutral molecule. Spectra are baseline-corrected and have been normalized to the height of the ECC peak of the neutral species.\label{fig:4}}
\end{figure*}

In Fig.~\ref{fig:4}a, the Raman spectra of [3]Ph and its charged states are reported. The main signals in the neutral molecule are centered at 1598 cm$^{-1}$ and 2032 cm$^{-1}$. They have been assigned to the C=C stretching in the phenyl rings and the collective oscillation of the carbon atoms along the \textit{sp} backbone, also called the Effective Conjugation Coordinate (ECC) mode \cite{sala_oxidation_2026}. The application of an oxidizing potential results in a strong evolution of the Raman spectrum, with the emergence of a strong signal at 2110 cm$^{-1}$ also characterized by a satellite peak. Furthermore, upon charging, the peak associated with the C=C stretching in the phenyl rings is enhanced and appears split in two peaks at 1578 cm$^{-1}$ and 1593 cm$^{-1}$.\\
The strong intensity of the Raman signal can be quite easily explained by considering the electronic absorption spectra in Fig.~\ref{fig:3}a. Indeed, [3]Ph$^+$ appears to be resonant with the 532 nm laser used to acquire the Raman spectra. However, this is not the case for [3]Ph$^-$, where the majority of the signal originates from the neutral molecule, and only a shoulder at 2072 cm$^{-1}$ is visible, likely associated with the ECC mode of the charged species.\\
DFT-calculated spectra (Fig.~\ref{fig:3}b) correctly assess the splitting of the C=C stretching mode and the progressive stiffening of the ECC mode when transitioning from a neutral species to a negative and a postive ion. This is especially interesting as it signals an underlying structural evolution that directly correlates to the trend observed in the optical absorption. A lack in quantitative agreement between the predicted and measured shifts is ascribed to the effects already discussed for the UV-visible spectra. \\
The evolution of the Raman spectrum of [5]Ph is analogous to that oh [3]Ph, as clearly seen in Fig.~\ref{fig:4}c. The artifacts of the charge-coupled device (CCD) induced by the strong luminescence background, likely originating from degradation products, does not allow a strict comparison with the computed curves in Fig.~\ref{fig:4}d even upon background subtraction. However, a relatively strong spectral feature arises at 2091 cm$^{-1}$. This can be interpreted as a charge-induced shift of the ECC mode of [5]Ph, which is found at 1980 cm$^{-1}$ in the neutral molecule.\\

\begin{figure*}[htb]
\centerline{\includegraphics[width=\linewidth]{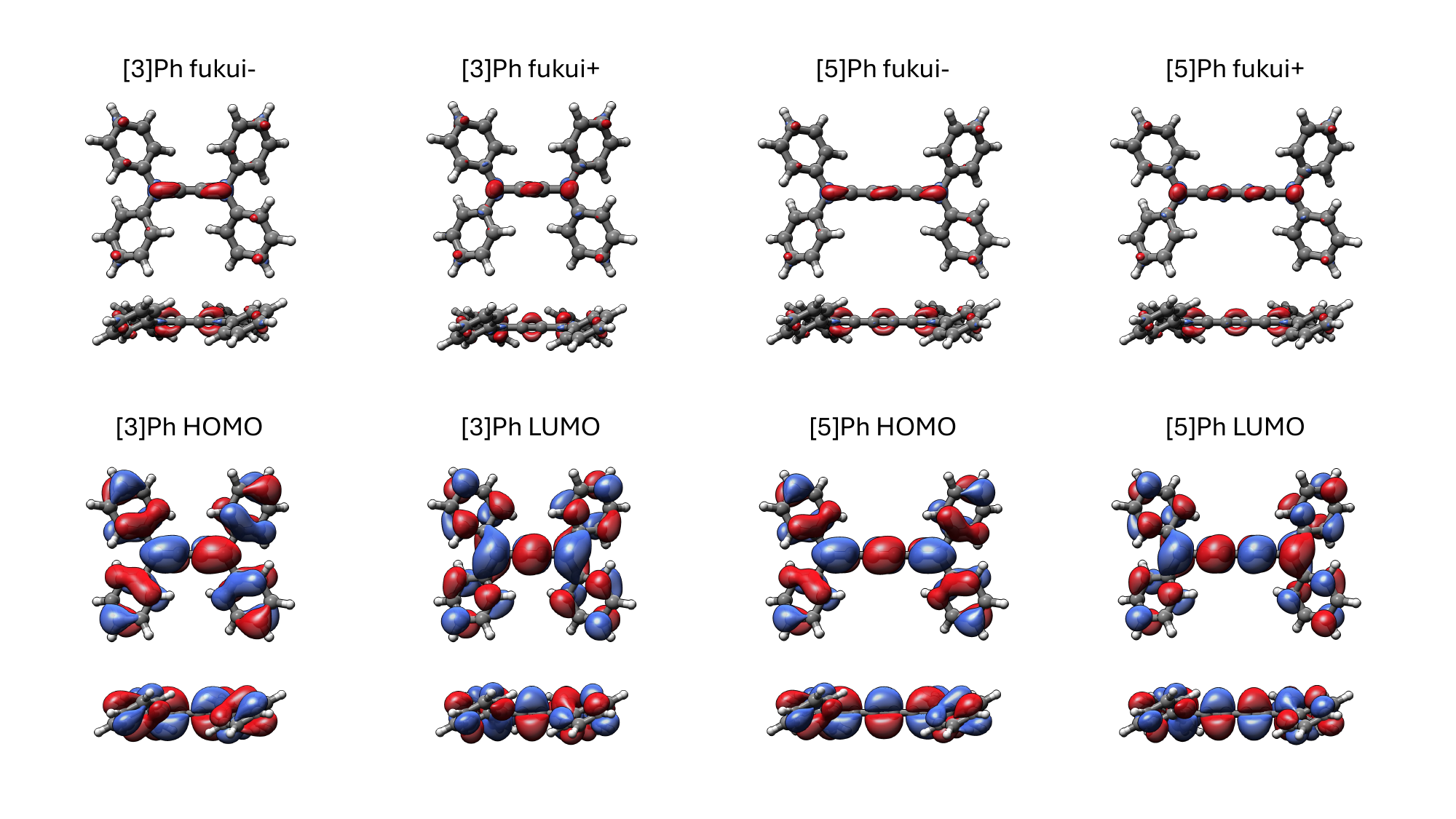}}
\caption{Fukui functions for electrophilic ($f^{-}$, oxidation) and nucleophilic ($f^{+}$, reduction) attack of [3]Ph and [5]Ph, computed at the B3LYP/6-311++G(d,p) level as finite-difference density changes on the optimised neutral geometry. Top and side views are shown for each panel (isosurfaces at $\pm 0.004$~a.u.; red: $f>0$, blue: $f<0$). In all cases the largest lobes are localised on the sp-carbon chain. Below the frontiers orbitals of [3]Ph and [5]Ph serve as comparison.\label{fig:fukui}}
\end{figure*}

These charge-induced shifts of the ECC mode reflect a substantial structural rearrangement of the sp-carbon backbone: DFT calculations show that, upon both oxidation and reduction, the chain evolves from a cumulenic towards a more bond-alternated (polyynic) geometry, as quantified by the increase in its BLA. Upon oxidation and reduction, the BLA of [3]Ph increases by 0.054 and 0.056~\AA{} (+60.0\% and +62.2\%, respectively), while that of [5]Ph increases by 0.049 and 0.048~\AA{} (+70.0\% and +68.6\%), as reported in Table S3 and Fig. S5 of the SI. The larger relative change in [5]Ph thus reflects its smaller neutral-state BLA rather than a stronger charge-induced distortion. The site of charge accommodation was probed through the Fukui functions $f^{+}$ and $f^{-}$, which measure the change in electron density upon addition and removal of one electron and thus approximate the densities of the orbital that is filled (LUMO \textit{i.e}, a proxy of $f^{+}$) and of the one that is emptied (HOMO \textit{i.e}, a proxy of $f^{-}$) \cite{Fukui1982}. Both functions locate their largest lobes along the sp-carbon chain (Fig.~\ref{fig:fukui}), indicating that the injected charge is primarily accommodated on the cumulenic backbone, although partially it appears delocalized onto the aryl termini. The two functions are moreover staggered along the chain: $f^{-}$ accumulates on the bonds across which $f^{+}$ is nodal, and \textit{vice versa}. Since density piled up between two carbon atoms denotes bonding character and a node denotes antibonding character, the HOMO ($f^{-}$) is bonding precisely across the bonds where the LUMO ($f^{+}$) is antibonding. Oxidation therefore depopulates a set of bonding interactions, while reduction populates the antibonding counterpart of the same set: the two processes act on the geometry in the same direction, elongating the outer C=C bonds and contracting the inner ones. Correspondingly, both oxidation and reduction induce a shift of the ECC mode towards higher energies.\\
These theoretical results allow us to rationalize the mechanism through which charge injection fine-tunes the optoelectronic and vibrational properties in cumulenes. Its localization on the sp backbone directly affects conjugation which in turn affects the vibrational structure (BLA) and thus modulates the optoelectronic properties.\\

As a final remark, it must be reported that upon application of a strong oxidizing potential to a solution of [3]Ph, an irreversible evolution in the UV--Visible spectra was observed (Fig. S6a of the SI), also evidenced by the formation of a bright red reaction product in the solution surrounding the working electrode. This could be interpreted as the formation of degradation products, possibly through a styrene-like polymerization. Indeed, by performing scanning electron microscopy on a custom-made Au-coated Si planar electrode, the formation of nanoparticles could be confirmed (Fig. S7 of the SI). The formation of similar nanostructures was also confirmed in the case of [5]Ph. In both cases, Raman spectroscopy of the electrodes showed the spectral signature associated with the ECC mode of the parent cumulene even after rinsing with dichloromethane (Fig. S6b of the SI). This observation is particularly interesting, as it could imply that the network formed after oxidative decomposition of the cumulenes may encapsulate pristine molecules, possibly hinting at a route for their stabilization in nanomaterials.\\
\section{Conclusions and Outlook}
This work establishes \textit{in-operando} UV–Visible and Raman spectroelectrochemistry as a means to access and characterize the full range of charge states of cumulenic CAWs in solution, minimizing influence from external factors such as chemical dopants. Three structures with increasing length have been studied: [1]Ph, [3]Ph and [5]Ph, where [1]Ph acted as a purely sp$^2$ carbon reference to assess the role of the aryl termini.\\
The strong modulation in UV-visible absorption and Raman spectra corroborated by Fukui-function analysis performed on results from DFT calculations suggest that the additional charge is preferentially accommodated on the sp backbone, resulting in an increased BLA. As charge injection directly influences sp-carbon conjugation, it represents a powerful approach to tune the cumulene optoelectronic properties, expanding their potential as tunable organic semiconductors and electrochromic materials. Understanding the structural evolution during device operation will serve as the basis for a more rational device design, where material selection will no longer be limited to neutral state material properties.\\
Given the promising results obtained in this study, it would be interesting to apply the same spectroelectrochemical method to study other sp carbon structures (\textit{e.g.} polyynes). However, in a previous work we have shown how electrochemical charge injection on H-terminated polyynic chains result in irreversible cross-linking to give sp-sp$^2$ nanoparticles \cite{10.1021/acs.jpcc.6c03100}. Adding phenyl rings as end-groups could help stabilize the charged states in short polyynes. From a computational standpoint, the role of the solvent in setting the molecule's geometry is worthy of a dedicated study, supported by explicit modeling of its interaction with the sp-conjugated cumulenes.

\subsection*{Author Contributions}

\textbf{M. Agozzino:} Conceptualization, Methodology, Formal analysis, Investigation, Data curation,
Writing – original draft, Visualization. \textbf{C. Picarelli:} Conceptualization, Methodology, Formal analysis, Investigation, Data curation,
Writing – original draft, Visualization. \textbf{C. Notarnicola:} Methodology, Validation, Investigation,
Writing – review \& editing. \textbf{V. S. Patel:} Resources, Investigation, Writing –
review \& editing. \textbf{R. R. Tykwinski:} Validation, Writing – review \& editing, Supervision. \textbf{M. Tommasini:} Validation, Writing – review \& editing, Supervision. \textbf{C.S.
Casari:} Conceptualization, Validation, Investigation, Resources, Data curation, Writing –
review \& editing, Supervision, Project administration, Funding acquisition.

\subsection*{Acknowledgments}
C.S.C. acknowledges partial funding from the European Research Council (ERC) under the European Union's Horizon 2020 Research and Innovation Program ERC Consolidator Grant (ERC CoG2016 EspLORE Grant Agreement 724610, website: www.esplore.polimi.it). R.R.T. gratefully acknowledges support from the Natural Sciences and Engineering Research of Canada (RGPIN-2023-04000). C.P. and M.T. gratefully acknowledge support by ICSC-Centro Nazionale di Ricerca in High Performance Computing, Big Data, and Quantum Computing funded by European Union-NextGenerationEU.

\subsection*{Conflicts of Interest}

The authors declare no conflicts of interest.

\subsection*{Data Availability Statement}

The data supporting the findings reported in this study can be found in the repository \url{https://doi.org/10.5281/zenodo.23887514}.

\printbibliography



\section*{Supplementary material}

# Experimental Methods

## Spectroelectrochemical measurements

Tetraphenylbutatriene ([3]Ph) and tetraphenylhexapentaene ([5]Ph) were synthesised according to a previously reported procedure [1, 2]. Analytes were kept refrigerated, and 2 mg/mL solutions were prepared immediately before electrochemical testing. Electrochemical and spectroscopic measurements were conducted in air using dichloromethane (DCM, For analysis, Supelco) as the solvent. DCM was stored over molecular sieves (3Å, Sigma-Aldrich) and deaerated by bubbling nitrogen gas for several minutes. Tetraphenylethene ([1]Ph) was acquired from Sigma-Aldrich with a purity of 98% and used as received. Tetrabutylammonium tetrafluoroborate (TBA-TFB, $\geq$ 99.0%, Sigma-Aldrich) was used as the supporting electrolyte at a concentration of 0.1 M.

To perform spectroelectrochemical measurements, a three-electrode setup was used, employing platinum wires (250 µm, 99.99%, Goodfellow Cambridge Ltd.) as working, counter, and pseudo-reference electrodes. Electrochemical setup during UV–Visible and Raman spectroscopy measurements was based on a quartz cuvettes with optical path lengths of 1 and 10 mm (Hellma Analytics), respectively. Data were acquired using a Palmsens 4 potentiostat.

Raman spectroscopy measurements were performed using a Renishaw inVia Raman microscope equipped with two diode-pumped solid-state lasers ($\lambda$ = 532 or 660 nm) and a 1800 lines/mm grating. The laser power on the sample was set to about 35 mW in both cases.

UV–Visible spectra were acquired at room temperature using a Shimadzu UV-1800 scanning spectrophotometer with a detection range of 190–1100 nm and a spectral resolution of 0.5 nm. Where possible, the analyte concentration was reduced to 1 mg/mL to save sample, more details on the concentrations can be found in the data shared. The use of an internal reference such as ferrocene/ferrocenium was avoided to minimize external influence on the recorded spectroscopic data. To gain information on the redox potential that were relevant for in-operando measurements, a simple Pt pseudo-reference electrode was adopted also for the cyclic voltammetry measurements.

The deposition of degradation products on the working electrode was studied using gold-coated silicon electrodes fabricated with an Edwards E306 thermal evaporator. Au films (45 nm, 99.9%, Mateck) were deposited on Si wafers (test grade, Siegert Wafer) with a 5 nm titanium adhesion-promoting layer (97.5% purity, Sigma-Aldrich). Raman spectra of the electrodes were performed using a similar Raman setup equipped with an $Ar^+$ laser emitting at 514 nm and a 1800 lines/mm grating. Scanning electron microscopy (SEM) images of the electrodes were collected using a Zeiss Supra 40 field-emission SEM, keeping the accelerating voltage at 5 kV to avoid damaging the sample.

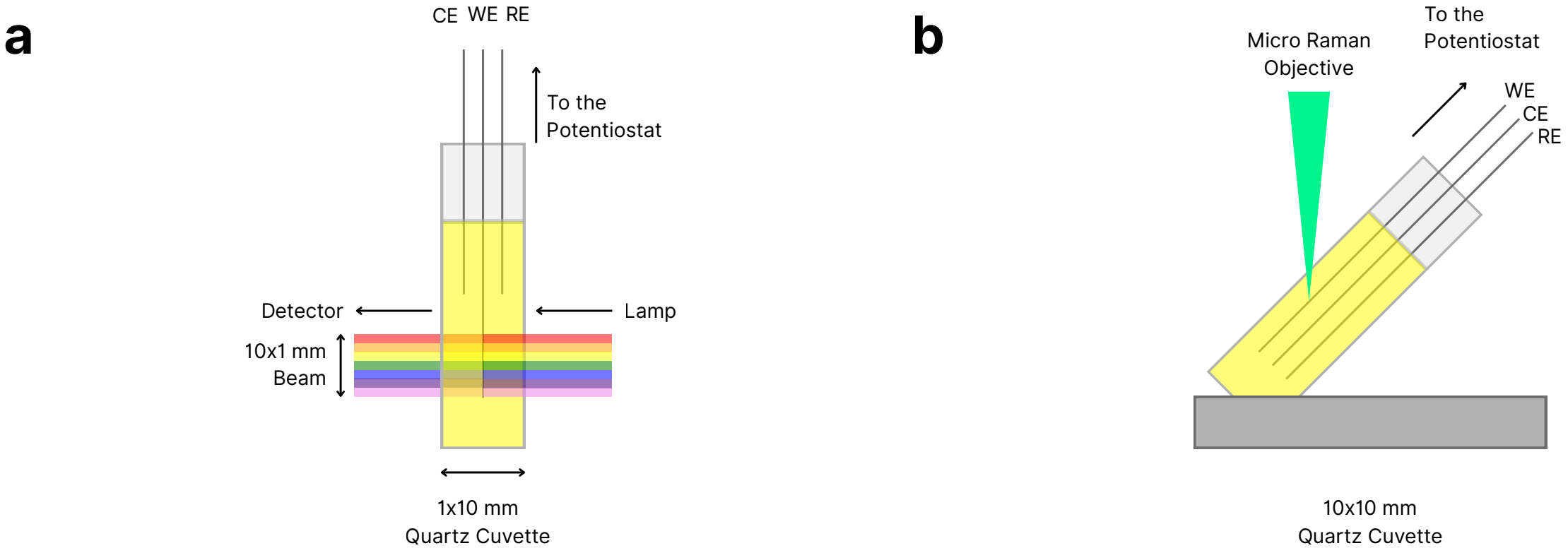


Figure S1: Schematic representation of the setup developed to perform in-operando **a)** UV-Visible and **b)** Raman spectroscopy.

Table S1: Electrochemical parameters extrapolated from the CV measurements.

| Potentials in V vs Pt | $\mathbf{E_{p_{ox}}}$ | $\mathbf{E_{p_{red}}}$ | $\mathbf{E_{1/2}}$ | $\mathbf{E_{UV}}$ | $\mathbf{E_{Raman}}$ |
| --- | --- | --- | --- | --- | --- |
| **[1]Ph** | | | | | |
| $[1]Ph \leftrightarrow [1]Ph^{+} + e^{-}$ | 1.40 | 1.31 | 1.355 | 1.600 | - |
| **[3]Ph** | | | | | |
| $[3]Ph \leftrightarrow [3]Ph^{+} + e^{-}$ | 0.98 | 0.79 | 0.885 | 1.300 | 1.100 |
| $[3]Ph + e^{-} \leftrightarrow [3]Ph^{-}$ | -1.74 | -1.90 | -1.82 | -1.800 | -2.000 |
| **[5]Ph** | | | | | |
| $[5]Ph \leftrightarrow [5]Ph^{+} + e^{-}$ | 0.79 | - | - | 1.000 | 1.500 |
| $[5]Ph^{+}e^{-} \leftrightarrow [5]Ph^{-}$ | -1.54 | -1.72 | -1.63 | -1.4 | - |

## Computational details

All electronic-structure calculations were performed with the Gaussian program package [3]. The equilibrium geometries of [1]Ph, [3]Ph and [5]Ph were fully optimized in each of their three redox states (namely neutral, radical cation and radical anion) at the DFT level, using the B3LYP hybrid functional [4, 5] and the 6-311++G(d,p) basis set. Grimme's D3 empirical dispersion correction with Becke–Johnson damping (D3BJ) [6, 7] was included in all optimizations, and an ultra-fine integration grid was used throughout to ensure tight numerical convergence. The reliability of the computed geometries was further assessed by comparison with the single-crystal X-ray structures of the same compounds [8, 9, 10]. As reported in Table S2, the optimised sp-carbon chain bond lengths closely reproduce the experimental ones for [1]Ph, [3]Ph and [5]Ph, with deviations of the order of 0.01 Å. The bond-length alternation is slightly underestimated at the B3LYP-D3BJ level consistent with the known tendency of this functional and with the additional bond localisation imposed by crystal packing. This agreement validates the gas-phase geometries used throughout this work.

Table S2: sp-carbon chain bond lengths and bond-length alternation (BLA) of the neutral molecules, in Å. Calculated values were obtained at the B3LYP-D3BJ/6-311++G(d,p) level in the gas phase; experimental values are taken from the single-crystal X-ray structures of [1]Ph (CCDC 1275289[8]), [3]Ph (CCDC 1817320[9] and [5]Ph (CCDC 2142926[10]).

| | | C1–C2 | C2–C3 | C3–C4 | C4–C5 | C5–C6 | **BLA** |
|---|---|---|---|---|---|---|---|
| **[1]Ph** | DFT | 1.361 | – | – | – | – | – |
| | X-ray | 1.356 | – | – | – | – | – |
| **[3]Ph** | DFT | 1.339 | 1.249 | 1.339 | – | – | 0.090 |
| | X-ray | 1.344 | 1.252 | 1.344 | – | – | 0.092 |
| **[5]Ph** | DFT | 1.339 | 1.255 | 1.298 | 1.255 | 1.339 | 0.070 |
| | X-ray | 1.350 | 1.253 | 1.312 | 1.254 | 1.352 | 0.084 |

The open-shell radical cation and radical anion were treated as spin doublets within the spin-unrestricted (UB3LYP) formalism. Spin contamination was negligible in every case, with $\langle \hat{S}^2 \rangle$ ranging between 0.759 and 0.766 before annihilation (0.750 after; Table S3), close to the exact value of 0.75 for a pure doublet, so that unprojected UB3LYP results can be considered reliable [11].

Harmonic vibrational frequencies and Raman scattering activities were computed analytically at the same level of theory. Simulated Raman spectra were obtained by convoluting the computed harmonic frequencies with Raman activity-weighted Lorentzians line shapes (FWHM = 10 $cm^{-1}$). For the preparation of the figures, the simulated spectra were uniformly scaled by a factor of 0.9777, obtained by matching the computed C=C stretching mode of the phenyl rings in neutral [3]Ph to its experimental Raman value (1598 $cm^{-1}$).

Vertical excitation energies and oscillator strengths of the lowest 100 excited states were computed with the TD-DFT method at the B3LYP/6-311++G(d,p) level considering the optimised geometries. For the doped species the lowest dipole-allowed excitation corresponds to a SOMO→SUMO one-electron promotion between the frontier $\pi$–$\pi^*$ orbitals of the charged molecules. Simulated UV-Vis spectra were generated by convoluting the transitions computed by TD-DFT with Lorentzians line shapes (FWHM = 0.25 eV).

To assess the sensitivity of the results to functional choice and solvent effects, benchmark calculations were carried out on the three redox states of [3]Ph. The range-separated hybrid $\omega$B97X-D functional set [12] was employed to probe a different treatment of long-range exchange with respect to B3LYP. This is the same choice adopted in the related study of the $FeCl_3$ oxidation of [3]Ph [13]. Implicit solvation was introduced through the polarizable continuum model (PCM) [14] using dichloromethane, to match the experimental conditions. B3LYP, B3LYP with PCM(DCM), and $\omega$B97X-D provide a similar description of the spectral changes upon charging, reproducing the same direction and relative magnitude of the charge-induced shifts (Fig. S2). None of these theoretical approaches, however, quantitatively reproduces the absolute vibrational wavenumbers and transition energies: the observed discrepancies reflect the significant role of the surrounding medium, whose accurate description would require the explicit inclusion of solvent molecules [15, 16, 17]. Since our aim here is to rationalize the spectroscopic trends rather than to reach spectroscopic accuracy, the gas-phase B3LYP-D3BJ/6-311++G(d,p) level was deemed sufficiently accurate and retained for the systematic comparison across the [1]Ph/[3]Ph/[5]Ph series. Computed transition energies and frequencies of the charged species are therefore reliable on a relative rather than an absolute scale, as explicit solvent stabilization and possible ion pairing with the supporting electrolyte are not accounted for.

# Supporting Discussion

## [3]Ph benchmark

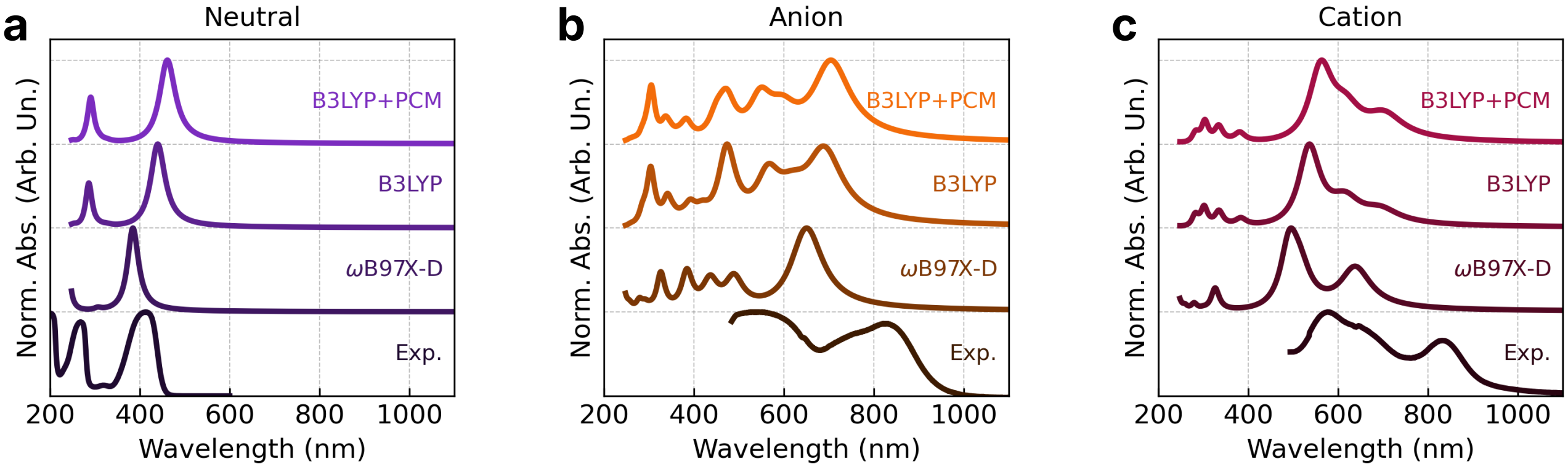


Figure S2: Benchmark of the computed UV-Vis absorption spectra of [3]Ph in its **a)** neutral, **b)** anionic and **c)** cationic state, used to assess the sensitivity of the results to the choice of functional and to solvent effects. In each panel three levels of theory are compared: gas-phase B3LYP-D3BJ/6-311++G(d,p) (the level adopted throughout this work), the range-separated hybrid $\omega$B97X-D/cc-pVTZ, and B3LYP-D3BJ/6-311++G(d,p) combined with an implicit solvation model (PCM, dichloromethane). The three schemes provide a mutually consistent description of the charge-induced spectral changes, reproducing the same direction and relative magnitude of the shifts, which supports the use of the gas-phase B3LYP-D3BJ level for the systematic comparison across the [1]Ph/[3]Ph/[5]Ph series.

## Open-shell doped species and spin contamination

The radical cation and radical anion of each cumulene were treated as spin doublets ($M = 2$) within the spin-unrestricted (UB3LYP) formalism. For $\pi$-conjugated open-shell radical ions, unrestricted DFT can suffer from spin contamination, *i.e.* a mixing of higher spin multiplicities into the nominal doublet wavefunction, which may compromise the reliability of the computed geometries, vibrational frequencies and electronic transitions. We therefore monitored the expectation value of the total spin operator, $\langle \hat{S}^2 \rangle$, for all charged species. As summarised in Table S3, the computed values lie in the narrow range 0.759–0.766, only 1–2% above the exact value of 0.750 expected for a pure doublet, and collapse to $\approx 0.750$ upon annihilation of the first spin contaminant. Spin contamination is thus negligible across the whole [1]Ph/[3]Ph/[5]Ph series for both cations and anions, confirming that the unrestricted description provides a physically sound doublet ground state for the doped chains.

## Sensitivity of the spectra to the low-frequency ring motion

The optimised structures feature a very low-frequency normal mode at $\sim 90$ cm$^{-1}$ in which each aryl ring rotates about its own ipso–para axis, while the displacements of the sp-carbon backbone remain negligible (Fig. S3). Collectively, this motion carries the terminal aryl rings from their almost coplanar equilibrium arrangement towards a mutually parallel, face-to-face orientation, thereby opening a slot between the two $\pi$ faces. Its vibrational quantum lies below the thermal energy at room temperature ($k_{\mathrm{B}}T = 0.59$ kcal mol$^{-1}$ at 298 K), so that the mode is easily thermally excited.

Table S3: Expectation value of the total spin operator $\langle \hat{S}^2 \rangle$ for the radical cation and radical anion of [1]Ph, [3]Ph and [5]Ph, computed at the UB3LYP-D3BJ/6-311++G(d,p) level, before and after annihilation of the first spin contaminant. The reference value for a pure doublet is $\langle \hat{S}^2 \rangle = 0.750$.

| | $\langle \mathbf{\hat{S}^2} \rangle$ | |
|---|---|---|
| Species | **before annih.** | **after annih.** |
| **[1]Ph** | | |
| $[1]Ph^{+}$ | 0.7592 | 0.7501 |
| $[1]Ph^{-}$ | 0.7597 | 0.7501 |
| **[3]Ph** | | |
| $[3]Ph^{+}$ | 0.7628 | 0.7502 |
| $[3]Ph^{-}$ | 0.7605 | 0.7501 |
| **[5]Ph** | | |
| $[5]Ph^{+}$ | 0.7660 | 0.7502 |
| $[5]Ph^{-}$ | 0.7641 | 0.7501 |

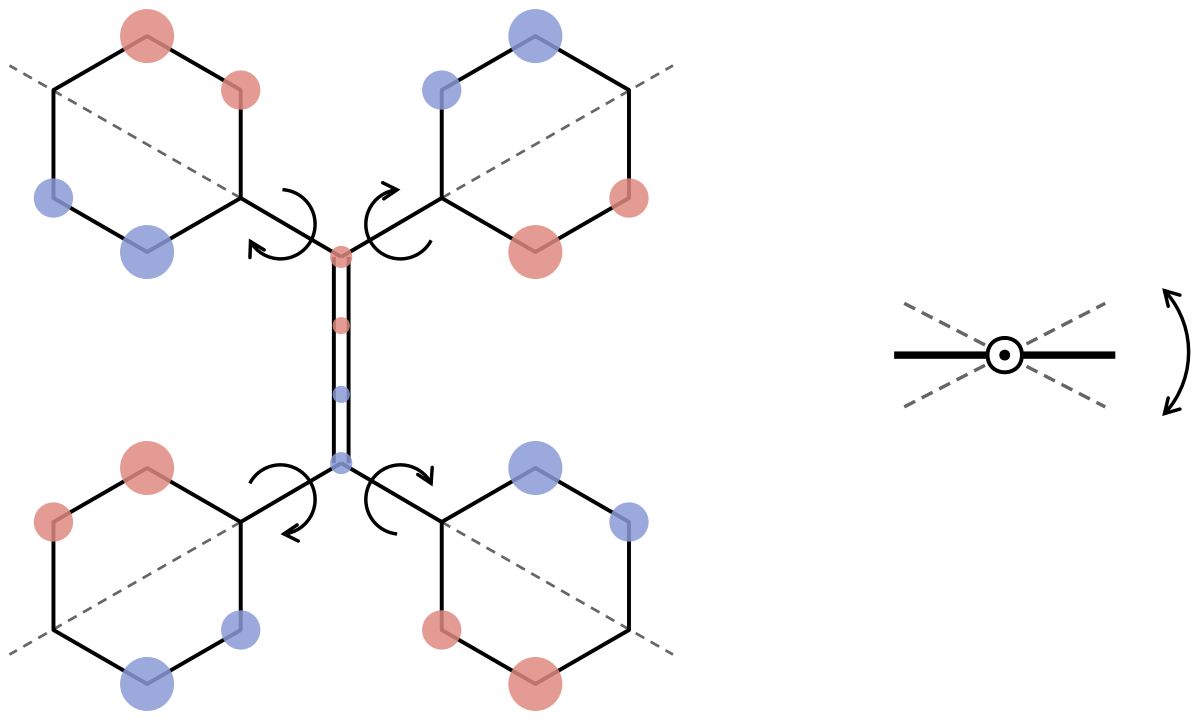

Figure S3: Atomic displacements of the $\sim 90$ $cm^{-1}$ normal mode of neutral [3]Ph (B3LYP-D3BJ/6-311++G(d,p)). Circles represent the components perpendicular to the molecular plane, with area proportional to the amplitude; red and blue denote opposite phases. Each aryl ring rotates about its own ipso–para axis (dashed lines, curved arrows), while the displacements of the sp-carbon backbone are negligible. Inset: a single ring viewed along that axis.

To assess the impact of this motion on the observables, the Raman and UV-Vis spectra were computed along the displacement of this mode (Fig. S4). Distorted geometries were generated by displacing the optimised structure along the eigenvector of this mode, using the mass-weighted normal coordinate $Q$ ($amu^{1/2}$ Å), on a uniform grid of 21 points spanning $Q = -7.5$ to $+7.5$ in steps of 0.75; no further relaxation was performed. Spectra were computed for the geometries lying within a few $k_{\mathrm{B}}T$ of the optimised structure corresponding to energy ranges of up to 2.69, 2.59 and 2.71 kcal $mol^{-1}$ (4.5, 4.4 and 4.6 $k_{\mathrm{B}}T$), respectively.

The grid deliberately extends beyond the window that would be thermally accessible in the gas phase, since the gas-phase profile is not expected to govern the population of this coordinate in solution. Crucially, the slot between the aryl rings exists only at displaced geometries: a dichloromethane molecule may establish contacts with the phenyl rings, so that the displaced structures may be specifically stabilised by the solvent with respect to the gas-phase profile of Fig. S4. Such a stabilisation is inaccessible to an implicit solvent model such as the polarizable

continuum, which cannot reward the formation of a discrete cavity.

Along this coordinate the computed ECC frequency of neutral [3]Ph decreases from 2178 to 2138 $cm^{-1}$, *i.e.* in the same direction as, and accounting for a sizeable fraction of, the residual theory–experiment offset discussed in the main text. This offers a possible microscopic rationale for those discrepancies, and suggests that specific solvent packing around the aryl rings may contribute to them [15, 16, 17].

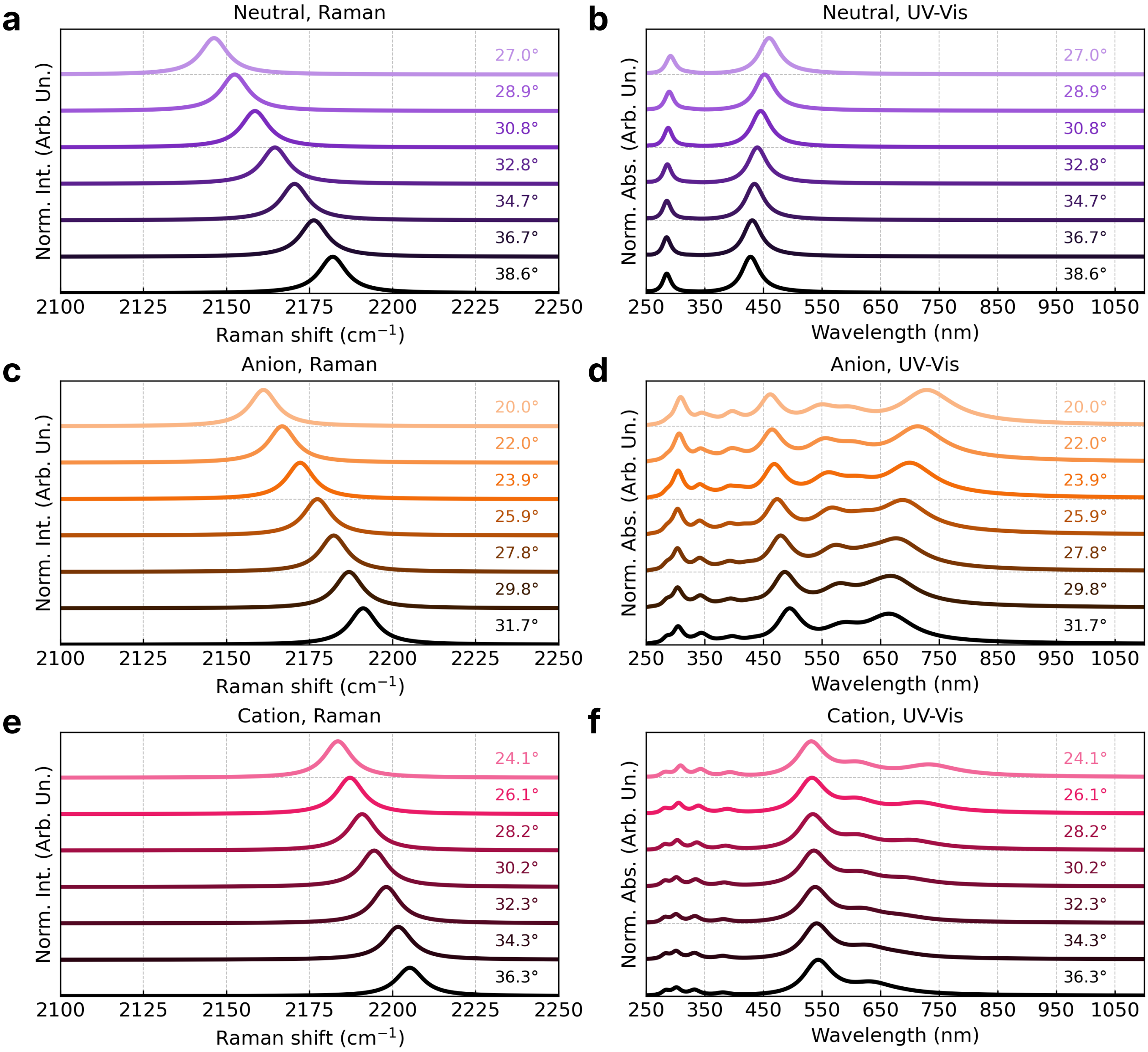


Figure S4: Evolution of the computed **a)** Raman and **b)** UV-Vis spectra of neutral [3]Ph along the displacement of the $\sim 90$ $cm^{-1}$ normal mode associated with the opening/closing of the gap between the terminal aryl rings. Both the ECC frequency (shift from 2178 to 2138 $cm^{-1}$) and the lowest electronic transition (shifts from 490 to 525 nm) are markedly sensitive to this conformational coordinate. An analogous effect can be seen both for $[3]Ph^{-}$ (**c** and **d**) and $[3]Ph^{+}$ (**e** and **f**)

## Bond-length alternation (BLA)

The degree of $\pi$-electron (de)localisation along the sp-carbon backbone was quantified through the bond-length alternation (BLA), defined as the difference between the average length of the odd-position (longer) bonds minus that of the even-position (shorter) bonds along the cumulenic chain, $\mathrm{BLA} = \langle d_{\mathrm{C-C}} \rangle - \langle d_{\mathrm{C=C}} \rangle$. BLA values were extracted from the B3LYP-D3BJ/6-311++G(d,p) optimised geometries of each molecule in its neutral, cationic and anionic state. The individual C–C bond lengths along the chain and the resulting BLA are reported in Table S4. Upon doping the BLA increases, reflecting a progression towards a more polyynic (bond-alternated) backbone, in line with the charge-induced blue shift of the ECC Raman mode discussed in the main text.

Table S4: C=C bond lengths along the carbon chain and bond-length alternation (BLA) for [1]Ph, [3]Ph and [5]Ph in their neutral, cationic and anionic states, from B3LYP-D3BJ/6-311++G(d,p) optimised geometries. BLA is defined as the mean length of the odd-position (longer) bonds minus that of the even-position (shorter) bonds; it is not defined for [1]Ph, which has a single chain bond.

| Species | C1–C2 (Å) | C2–C3 (Å) | C3–C4 (Å) | C4–C5 (Å) | C5–C6 (Å) | **BLA** (Å) |
| --- | --- | --- | --- | --- | --- | --- |
| **[1]Ph** | | | | | | |
| [1]Ph | 1.361 | – | – | – | – | – |
| $[1]Ph^{+}$ | 1.422 | – | – | – | – | – |
| $[1]Ph^{-}$ | 1.469 | – | – | – | – | – |
| **[3]Ph** | | | | | | |
| [3]Ph | 1.339 | 1.249 | 1.339 | – | – | 0.090 |
| $[3]Ph^{+}$ | 1.373 | 1.229 | 1.373 | – | – | 0.144 |
| $[3]Ph^{-}$ | 1.380 | 1.234 | 1.380 | – | – | 0.146 |
| **[5]Ph** | | | | | | |
| [5]Ph | 1.339 | 1.255 | 1.298 | 1.255 | 1.339 | 0.070 |
| $[5]Ph^{+}$ | 1.370 | 1.235 | 1.322 | 1.235 | 1.370 | 0.119 |
| $[5]Ph^{-}$ | 1.373 | 1.240 | 1.329 | 1.240 | 1.373 | 0.118 |

Fig. S5 shows the bond length difference of the charged species with respect to the corresponding neutral species. In other words it displays the relaxation upon charging of each bond. The relaxation pattern is evident along the sp-backbone and it decays by about one order of magnitude on the aryl moieties.

## Fukui analysis

The spatial localisation of the injected charge was investigated through a Fukui-function analysis[18]. Single-point densities were computed at the B3LYP/6-311++G(d,p) level on the optimised neutral geometry of each cumulene for the $N$-, $(N+1)$- and $(N-1)$-electron systems, and combined into the finite-difference Fukui functions for nucleophilic ($f^{+}$) and electrophilic ($f^{-}$) attack,

$$f^{+}(\mathbf{r}) = \rho_{N+1}(\mathbf{r}) - \rho_{N}(\mathbf{r}), \qquad f^{-}(\mathbf{r}) = \rho_{N}(\mathbf{r}) - \rho_{N-1}(\mathbf{r}), \tag{1}$$

where $\rho_{N+1}$, $\rho_{N}$ and $\rho_{N-1}$ are the electron densities of the anionic, neutral and cationic species, respectively. If one neglects the relaxation of the molecular orbitals going from neutral to

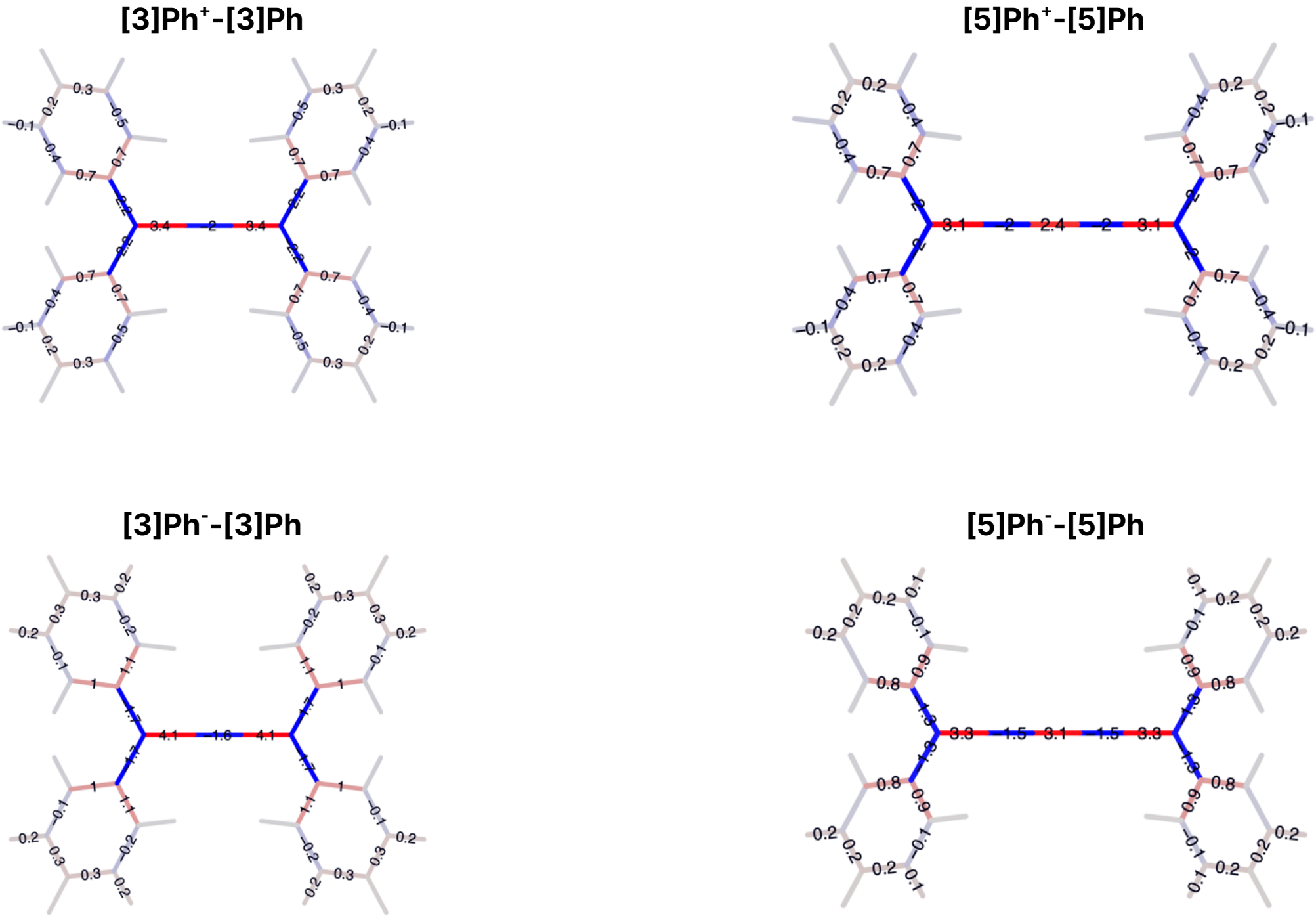


Figure S5: Charge-induced changes in C=C bond lengths (in pm) upon oxidation (top) and reduction (bottom), computed as the difference between the charged and neutral optimised geometries at the B3LYP-D3BJ/6-311++G(d,p) level. Red denotes bond elongation ($\Delta d > 0$), blue bond contraction ($\Delta d < 0$). The largest changes occur along the carbon chain, while the aryl end groups are only marginally affected.

charged species, the fukui function can be abbroximated with the charged densities of the frontiers orbitals:

$$f^+(\mathbf{r}) \approx \rho_{LUMO}(\mathbf{r}), \qquad\qquad f^-(\mathbf{r}) \approx \rho_{HOMO}(\mathbf{r}). \tag{2}$$

As shown in Fig. 4 of the main text, both $f^+$ and $f^-$ display their largest lobes along the sp-carbon backbone. The cumulenic carbons carry the largest individual contributions identifying the chain as the primary redox-active site, although a non-negligible fraction of the density is delocalised over the aryl end groups. The the frontiers orbitals of [3]Ph and [5]Ph depicted in Fig. 4 (Main text) serve as comparison to the fukui functions $f^+$ and $f^-$ above them.

Inspection of the same figure further shows that the lobes of $f^-$ and $f^+$ are staggered along the chain: $f^-$ accumulates on the bonds across which $f^+$ is nodal, and *vice versa*. Since density piled up between two carbon atoms denotes bonding character and a node denotes antibonding character, this indicates that the HOMO is bonding precisely across the bonds where the LUMO is antibonding. Oxidation therefore depopulates a set of bonding interactions, while reduction populates the antibonding counterpart of the same set: the two processes act on the geometry in the same direction, elongating the outer C=C bonds and contracting the inner ones, and both increase the BLA. This accounts for the nearly identical BLA of the cation and the anion (Table S4) and, correspondingly, for the similar charge-induced upshift of the ECC mode observed for either sign of the injected charge.

# Oxidative decomposition

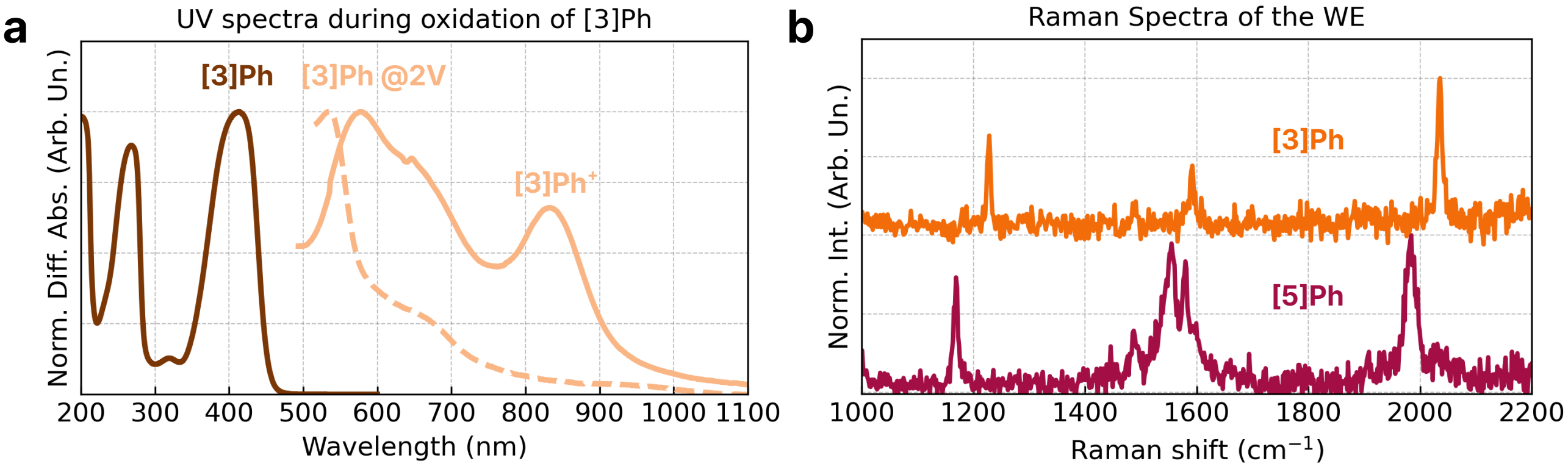


Figure S6: **a)** Uv-Visible spectrum recorded by setting at 2V vs Pt a platinum working electrode immersed in a 2 mg/ml solution of [3]Ph in DCM. For convenience, the spectrum attributed to the first oxidation product is reported. In the inset, the spectrum of the neutral molecule is plotted. **b)** Baseline-corrected Raman spectra of Au coated Si working electrode after a 400s potentiostatic run at 2V vs Pt in a 2 mg/ml solution of [3]Ph and [5]Ph. Before taking the measurement, both electrodes were rinsed with fresh DCM. The excitation wavelength is 514 nm and spectra were acquired using a 100X objective.

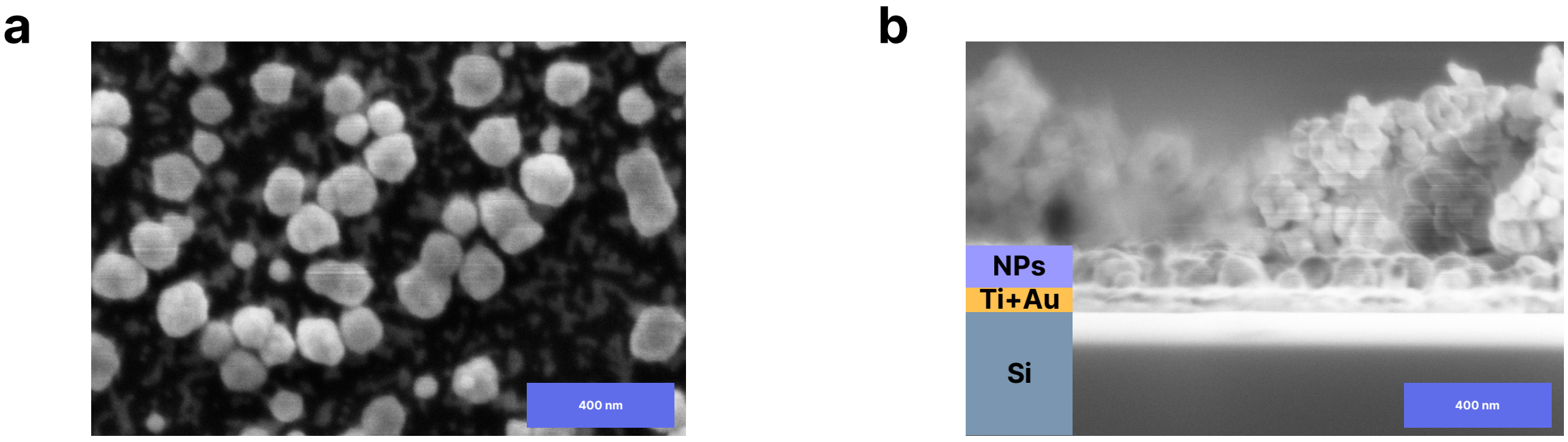


Figure S7: **a)** Planar scanning electron microscopy image of a Au coated Si electrode after a 400s potentiostatic run at 2V vs Pt in a 2 mg/ml solution of [3]Ph. **b)** Cross-sectional SEM image of a similar electrode after performing the same experiment in a solution containing [5]Ph.



\end{document}